\documentclass[hyperref,colorlinks=true, allcolors=blue,journal=jctcce,manuscript=article]{achemso}
\setkeys{acs}{doi=true}
\usepackage[english]{babel}

\usepackage[utf8]{inputenc} 
\usepackage{amsmath}
\usepackage{amsfonts}
\usepackage{amssymb}
\usepackage{mathtools}
\usepackage{graphicx}
\usepackage{physics}
\usepackage{tikz}
\usetikzlibrary{fit}
\usetikzlibrary{positioning}
\usetikzlibrary{decorations.pathmorphing, decorations.pathreplacing, decorations.markings, backgrounds}
\usepackage{tikz-network}
\usepackage[justification=centering]{caption,subcaption}
\usepackage{makecell}
\usepackage{afterpage}
\usepackage[ruled, vlined, linesnumbered]{algorithm2e}
\usepackage{xcolor, colortbl}
\usepackage{setspace}
\usepackage[version=4]{mhchem}
\usepackage[nohyperlinks, nolist]{acronym}
\usepackage{mciteplus}
\usepackage{booktabs}

\graphicspath{{figures/}}
\makeatletter
\def\input@path{{figures/}}
\makeatother

\pgfdeclaredecoration{simple line}{start}
{
  \state{start}[width = +0pt,
                next state=step]{
    \pgfpathmoveto{\pgfpoint{0pt}{0pt}}
  }
  \state{step}[auto end on length    = 3pt,
               auto corner on length = 3pt,               
               width=+1pt]
  {
    \pgfpathlineto{\pgfpoint{1pt}{0pt}}
  }
  \state{final}
  {}
}

\makeatletter
\def\pgf@stroke@inner@line@if@needed{%
  \ifdim\pgfinnerlinewidth>0pt\relax%
    \let\pgf@temp@save=\pgf@strokecolor@global
    \pgfsys@beginscope%
    {%
      \pgfsetrectcap
      \pgfsys@setlinewidth{\pgfinnerlinewidth}%
      \pgfsetstrokecolor{\pgfinnerstrokecolor}%
      \pgfsyssoftpath@invokecurrentpath%
      \pgfsys@stroke%
    }%
    \pgfsys@endscope%
    \global\let\pgf@strokecolor@global=\pgf@temp@save
  \fi%
}

\title{A multiwavelet-based charge redistribution analysis of (H$_2$O)$_2$ and (HF)$_2$ at the Hartree-Fock level: settling the role of basis set superposition error}

\author{Niklas Göllmann}
\affiliation{Hylleraas Centre, Department of Chemistry, UiT University of Troms\o{}, The Arctic University of Norway, N-9037 Troms\o{}, Norway}

\author{Luca Frediani}
\email{luca.frediani@uit.no}
\affiliation{Hylleraas Centre, Department of Chemistry, UiT University of Troms\o{}, The Arctic University of Norway, N-9037 Troms\o{}, Norway}

\author{Ida-Marie Høyvik}
\email{ida-marie.hoyvik@ntnu.no}
\affiliation{Department of Chemistry and Biomedical Sciences, Norwegian University of Science and Technology, N-7491 Trondheim, Norway}
\makeatletter
\renewcommand{\@cite}[1]{
{$\!\! ^{(#1)}$}}
\makeatother

\begin{acronym}
\acro{AO}{atomic orbital}
\acro{AE}{Absolutely Localized Molecular Orbital}
\acro{ALMO}{Absolutely Localized Molecular Orbital}
\acro{API}{Application Programmer Interface}
\acro{AUS}{Advanced User Support}
\acro{BE}{Binding Energy}
\acrodefplural{BE}[BEs]{Binding Energies}
\acro{BEM}{Boundary Element Method}
\acro{BO}{Born-Oppenheimer}  
\acro{BSSE}{Basis Set Superposition Error}
\acro{CBS}{complete basis set}
\acro{CC}{Coupled Cluster}
\acro{CI}{Configuration Interaction}
\acro{CTA}{Charge Transfer Analysis}
\acro{CTCC}{Centre for Theoretical and Computational Chemistry}
\acro{CoE}{Centre of Excellence}
\acro{DC}{dielectric continuum}  
\acro{DD}{domain decomposition}
\acro{DFT}{density functional theory}  
\acro{DKH}{Douglas-Kroll-Hess}
\acro{DMRG}{density matrix renormalization group}  
\acro{EFP}{effective fragment potential}
\acro{ECP}{effective core potential}
\acro{EU}{European Union}
\acro{FMM}{fast multipole method}
\acro{FCI}{Full Configuration Interaction}
\acro{GGA}{generalized gradient approximation}
\acro{GPE}{Generalized Poisson Equation}
\acro{GTO}{Gaussian Type Orbital}
\acro{HF}{Hartree-Fock}  
\acro{HPC}{high-performance computing}
\acro{Hylleraas}[HC]{Hylleraas Centre for Quantum Molecular Sciences}
\acro{IEF}{Integral Equation Formalism}
\acro{IEFPCM}{Integral Equation Formalism \ac{PCM}}
\acro{IGLO}{individual gauge for localized orbitals}
\acro{IMOM}{Initial Maximum Overlap Method}
\acro{KB}{kinetic balance}
\acro{KS}{Kohn-Sham}
\acro{LAO}{London atomic orbital}
\acro{LAPW}{linearized augmented plane wave}
\acro{LDA}{local density approximation}
\acro{MAD}{mean absolute deviation}
\acro{maxAD}{maximum absolute deviation}
\acro{MM}{molecular mechanics}  
\acro{MCSCF}{multiconfiguration self consistent field}
\acro{MPA}{multiphoton absorption}
\acro{MPO}{matrix product operator}
\acro{MPS}{matrix product state}
\acro{MRA}{multiresolution analysis}
\acro{MSDD}{Minnesota Solvent Descriptor Database}
\acro{MOM}{Maximum Overlap Method}
\acro{MO}{molecular orbital}
\acro{MW}{multiwavelet}
\acro{NAO}{numerical atomic orbital}
\acro{NBO}{natural bond orbital}
\acro{NeIC}{nordic e-infrastructure collaboration}
\acro{NO}{natural orbital}
\acro{KAIN}{Krylov-accelerated inexact Newton}
\acro{NMR}{nuclear magnetic resonance}
\acro{NP}{nanoparticle}  
\acro{NS}{Non-Standard}  
\acro{OLED}{organic light emitting diode}
\acro{PA}{population analysis}
\acro{PAW}{projector augmented wave}
\acro{PBC}{Periodic Boundary Condition}
\acro{PCM}{polarizable continuum model}
\acro{PSP}{pseudopotential}
\acro{PW}{plane wave}
\acro{QC}{quantum chemistry}  
\acro{QM/MM}{quantum mechanics/molecular mechanics}  
\acro{QM}{quantum mechanics}  
\acro{RCN}{Research Council of Norway}
\acro{RDM}{reduced density matrix}
\acrodefplural{RDM}{reduced density matrices}
\acro{RDM1}{1-body reduced density matrix}
\acrodefplural{RDM1}{1-body reduced density matrices}
\acro{RDM2}{2-body reduced density matrix}
\acrodefplural{RDM2}{2-body reduced density matrices}
\acro{RMSD}{root mean square deviation}
\acro{RKB}{restricted kinetic balance}
\acro{SC}{semiconductor}
\acro{SCF}{self-consistent field}
\acro{SCRF}{self-consistent reaction field}
\acro{STSM}{short-term scientific mission}
\acro{SAPT}{symmetry-adapted perturbation theory}
\acro{SERS}{surface-enhanced raman scattering}
\acro{STO}{Slater-Type Orbital}
\acro{WPREL}[WP1]{Work Package 1}
\acro{WPROP}[WP2]{Work Package 2}
\acro{WPAPP}[WP3]{Work Package 3}
\acro{WP}{Work Package}  
\acro{X2C}{exact two-component}
\acro{ZORA}{zero-order relativistic approximation}
\end{acronym}

\begin{document}

\maketitle

\begin{abstract}
 We use a multiwavelet implementation of the Hartree--Fock model, to assess charge redistribution upon dimerization in two hydrogen bonded molecules, \ce{(H2O)2} and \ce{(HF)2}. Multiwavelets are able to provide complete basis set limit results, and are therefore free from basis set superposition errors.    
 The assessment is carried out by computing the charge difference function which integrates the dimer density relative to the isolated monomer densities in real space. Using the charge difference function we can compute the amount of electron density transferred from one molecule to the other upon dimerization. By using multiwavelets as a reference, we can gauge how basis set superposition error, arising from using incomplete atomic orbital basis sets, affects the amount of electronic charge redistributed from one molecule to the other upon dimerization. Using charge difference functions, we show that, contrary to common belief, when using augmented basis sets (aug-cc-pVXZ) the amount of charge transfer is underestimated. Hence, increasing the cardinal number from X=D to X=Q approaches the complete basis set from below. For non-augmented basis sets (cc-pVXZ) the amount of charge-transfer is overestimated. For both dimers investigated, aug-cc-pVQZ gave charge redistribution results close to that of the multiwavelet implementation. 
\end{abstract}

\section{Introduction}
The 2011 IUPAC recommended definition of a hydrogen bond\cite{arunan2011definition-5c0} acknowledges the role of partial covalent bond formation. This partial covalency is due to the charge-transfer from the hydrogen bond acceptor to the hydrogen bond donor. Given the proposed IUPAC definition, it now seems widely accepted that intermolecular charge-transfer stabilizes the dimer formation. However, the amount of charge transferred between the hydrogen bonded molecules, and how much this stabilizes the interaction energy,  has been the origin of a scientific dispute. One important reason for this is the ambiguity of the definition of charge-transfer and the associated energy contribution. 
A second important reason is the \ac{BSSE}, arising from most electronic structure calculations employing a finite Gaussian basis set for calculations. Non-covalent interactions are weak interactions, and they are therefore sensitive to \ac{BSSE}. 

Hence, there are two main challenges when looking at charge-transfer upon dimerization, the definition of charge-transfer and the artifacts of \ac{BSSE}. Several approaches have been used to define and estimate charge-transfer between moieties in a dimer: molecular orbital coefficient based population analysis,\cite{mulliken1955electronic-a97,lowdin1950non-orthogonality-4c8} real-space integration of the electronic difference density (charge displacement function),\cite{visscher:2008,belpassi2010charge-transfer-8dc,ronca:2014} \ac{ALMO}-\ac{CTA},\cite{khaliullin2008analysis-a8d} \ac{NBO} framework\cite{foster1980natural-c61,reed1983natural-32d}, amplitude analysis from correlated models,\cite{schütz1998local-146,azar2012energy-f7e,schneider2016decomposition-7dc,folkestad2025orthogonal-54f}, and symmetry adapted perturbation theory\cite{stone1993computation-cc5,stone2009charge-transfer-466} to mention a few. We will not go into detail regarding these definitions, but we refer the reader to a recent discussion by Shen and Head-Gordon.\cite{shen2026is-476} In this paper, we will not provide another definition of ``true charge-transfer'' (as discussed in Ref. \citenum{shen2026is-476}), but rather consider the total \emph{charge redistribution} which appears upon dimerization. Hence, we focus only on the role of \ac{BSSE} in charge redistribution, and note that this charge redistribution may include polarization and repulsion effects. 

The effect of \ac{BSSE} on the computed amount of charge-transfer was early acknowledged,  and the use of a counterpoise correction\cite{jansen1969non-empirical-b7c,RN1171} was introduced to obtain improved results.\cite{sokalski1983improved-03c,cammi1985counterpoise-db9,gutowski1988interpretation-b38,glendening1994natural-7fc} Hence, its effect on the amount of charge-transfer have been subject to much debate in the literature, as illustrated by the discussion found in Refs. \citenum{stone2017natural-541,weinhold2018comment-504,stone2018reply-51e}  in connection with the use of \ac{NBO}.\cite{foster1980natural-c61,reed1988intermolecular-4de} 
In general, it has been shown that \ac{BSSE} leads to an overestimation of charge-transfer.\cite{sokalski1983improved-03c,stone2009charge-transfer-466,khaliullin2008analysis-a8d} 
Methodologies which are in general free of BSSE, such as local-basis formulations\cite{stoll1980use-5b4,gianinetti1996modification-4d4,nagata2001basis-1dd,khaliullin2006efficient-3f6} where each monomer only uses its own basis functions have been introduced and 
the aforementioned \ac{ALMO}\cite{khaliullin2006efficient-3f6} approach  is an example  this. However,  while it is \ac{BSSE} free to describe polarization, it still exhibits \ac{BSSE} for the charge-transfer estimation. Hence, large basis sets and/or counterpoise corrections are still needed.  Results from \ac{BSSE} corrected \ac{ALMO}-\ac{CTA} for large Gaussian basis sets results indicate that charge-transfer effects persist in the complete basis set limit.\cite{khaliullin2008analysis-a8d} However, converging to the complete basis set limit with atom-centered Gaussian basis sets is usually a slow process.

In this paper, we use a \ac{MW} implementation of Hartree--Fock\cite{Jensen101007s10910-022-01374-3} to investigate charge redistribution upon dimerization for the water dimer and the hydrogen fluoride dimer in the basis set limit.  In contrast to conventional implementations based on atom-centered Gaussian basis functions, the \ac{MW}
formalism provides a systematically improvable numerical representation\cite{Alpert101006jcph20027160} of functions (orbitals and densities) required for electronic structure calculations\cite{Harrison10106311791051}. With \acp{MW}, orbitals and densities are represented directly on an adaptive grid (each function has its own grid structure), using polynomials (the scaling functions) on each node. Adaptivity is achieved by using the wavelet functions to determine if and where a finer grid is required\cite{Alpert101006jcph20027160,Frediani101080002689762013810793}, and it is enabled by the disjoint support of the basis (no overlap in between adjacent grid nodes). Algorithm efficiency is achieved thanks to a combination of vanishing moments\cite{Alpert1011370524016} of the wavelet basis (compact representation of smooth functions), the use of the \ac{NS}-form\cite{Beylkin101016jacha200708001} of the operator (decoupling of scales when operators are applied), separated representation of operator kernels~\cite{Beylkin.10.1098/rspa.2008.0161,Frediani101080002689762013810793} and clever parallelization strategies across grids and across orbitals\cite{Wind101021acsjctc2c00982}. 
This allows calculations to be performed to a prescribed numerical threshold, yielding orbitals, densities, and derived properties with controlled precision, intended as the error in the total energy with respect to the \ac{CBS} limit. 
Previous results\cite{Jensen101021acsjpclett7b00255,Wind101021acsjctc2c00982} show that \ac{MW} calculations at precision threshold $\epsilon=10^{-4}$ (referred to a MW4) are on par with quadruple-Z results, and MW5 outperforms 5Z when the error with respect to the \ac{CBS} limit is considered.

Using \acp{MW}, we can generate a \ac{BSSE}-free results of energetics and properties\cite{Brakestad10106350046023}, including analysis of charge redistribution. The charge redistribution is quantified by using the charge displacement function\cite{visscher:2008}, i.e., a real-space integrated version of the difference between the dimer electronic density and the isolated monomer electronic densities. The real-space integration of the charge displacement function may be carried out both for \ac{GTO}-based and multiwavelet based calcluations. Hence, we use the multiwavelet charge displacement function as a \ac{CBS} limit reference, and show how the hierarchy of non-augmented and augmented Dunning's correlation consistent basis sets\cite{cc-pvXZ,aug-cc-pvXZ} perform. This enables an analysis of the effects of BSSE on charge redistribution in the two hydrogen bonded dimers. On the one hand this allows us to state conclusively that charge redistribution persists in the basis set limit; on the other hand, we can show how large \ac{GTO} basis sets are needed to reach the \ac{CBS} limit for the charge redistribution.  We note here that evaluating whether the \ac{CBS} limit is reached for the charge displacement function for Hartree--Fock using Gaussian orbitals, is not equivalent to reaching it for correlated energy calculations on a dimer. The latter will likely require larger Gaussian basis sets.

\subsection{Methodology}
\label{sec:methodology}

\subsubsection{Integration planes}
\label{sec:int_planes}
\begin{figure}[H]
    \centering
 \includegraphics[width = 0.9\textwidth]{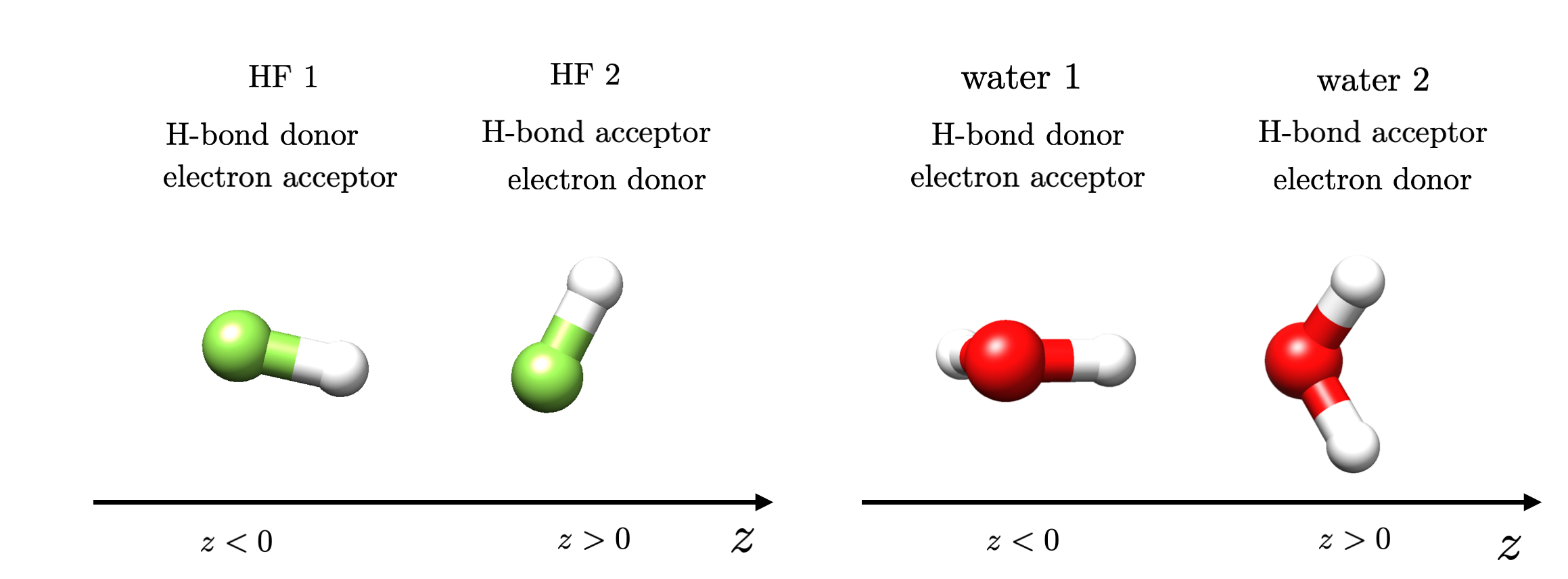}
    \caption{ Illustration of the two dimers, labeled according to H-bond donor/acceptor and electron donor/acceptor.}
    \label{fig:molecule_definition}
\end{figure}

In this section we describe the terminology for the integration planes between molecules in the investigated dimers. The dimer is placed inside a box containing the whole grid. The integration plane between the two monomers is perpendicular to the $z$ axis and is moved throughout the integration box between $z_{\text{min}}$ and $z_{\text{max}}$. The molecules are placed such that the hydrogen bond lies on the $z$ axis and its midpoint is located at the origin.
Molecule 1 lies in the negative part of the z-axis (see Figure \ref{fig:molecule_definition}). Hence, when the integration plane is placed at $z<0$ it is closer molecule 1, and closer to molecule 2 for $z>0$.

\subsubsection{Density differences and integration schemes}

The change in the electronic density upon dimerization is calculated as the difference between the electronic density for the dimer and the electronic densities of the two isolated monomers.  

\begin{equation}
\label{eq:rho_diff}
\Delta \rho(x,y,z) = \rho_\mathrm{dim}(x,y,z)- \rho_\mathrm{mon1}(x,y,z)-\rho_\mathrm{mon2}(x,y,z)
\end{equation}
From the density difference $\Delta \rho(x,y,z)$ we make use of two different integrated versions to illustrate charge redistribution in the dimer relative to the isolated monomers. The local charge difference at point $z$  of  $\Delta \rho(x,y,z)$ shows the details of the charge reorganization upon dimerization. The local charge at point $z$ if found by,
\begin{equation}
\Delta\rho(z) = \int_{-\infty}^{\infty}\int_{-\infty}^{\infty}\Delta\rho(x,y,z)\mathrm{d}x\mathrm{d}y.
\label{eq:charge_diff}
\end{equation}
In terms of quantifying charge redistribution, we use the one-dimensional charge displacement function\cite{visscher:2008,ronca:2014} along a chosen axis, $z$,
\begin{equation}
\Delta q(z) = -\int_{-\infty}^{z}\Delta\rho(z')\mathrm{d}z',
\label{eq:accumulated_charge_left}
\end{equation}
The negative sign indicates that excess electron density gives an excess negative charge since the electrons are negatively charged. We note also that, by definition, $\Delta \rho(z) = - \frac{d}{dz} \Delta q (z)$.

\subsection{Computational Details}

For all multiwavelet calculations, we use a development version of MRChem\cite{mrchem} and its underlying math library MRCPP\cite{mrcpp}. For the analysis of the MRChem results, we used the VAMPyR\cite{vampyr_paper, vampyr_zenodo} library. If not specified differently, MRChem calculations employ a world precision of $10^{-5}$ (MW5) and localized orbitals. The densities for the AO results are generated using \textsc{Serenity} 1.6.3~\cite{serenity_zenodo, unsleber_serenity_2018, serenity_2023} at the Hartree--Fock level of theory, using Dunning's correlation consistent basis sets cc-pVXZ~\cite{cc-pvXZ} and their respective augmented variants aug-cc-pVXZ~\cite{cc-pvXZ, aug-cc-pvXZ} with cardinal numbers X=D,T and Q.

The geometry of the water dimer is found through geometry optimization using ORCA 6.1.0 \cite{orca, ORCA6} with the def2-TZVP\cite{def2svp_tzvp_tzvppd} basis set and the DFT functional PBE\cite{pbe_pbe0_2}. The geometry of the HF dimer is taken from the A24 database, see Ref. \citenum{a24_2013}.

All supporting information for this paper (geometries, input and output files), as well as scripts to create the graphs in this paper can be found in a repository at DataverseNO~\cite{supporting_information}.

\section{Results}

\subsection{BSSE free charge redistribution at Hartree--Fock level}
\label{sec:mrchem_results}

\begin{figure}[H]
    \centering
    \includegraphics[width = 1.0\textwidth]{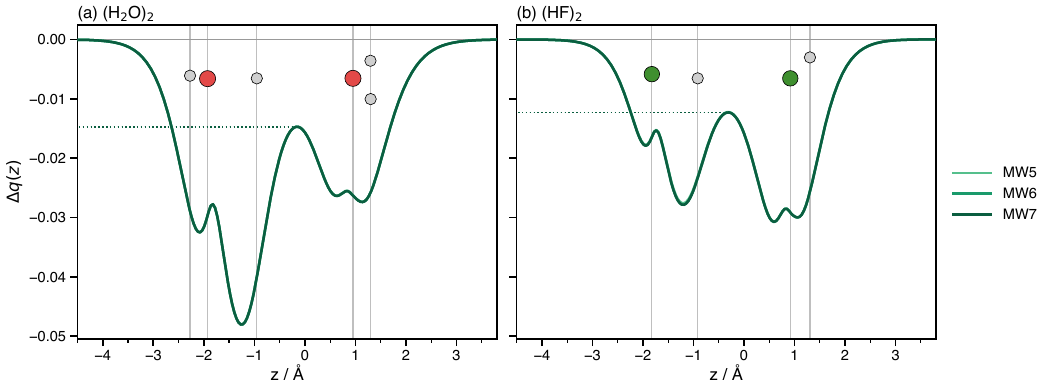}
    \caption{Charge difference, $\Delta q(z)$, upon dimerization for a) (H$_2$O)$_2$ and b) (HF)$_2$. Negative values indicate that the left monomer has excess negative charge, while the right monomer has excess positive charge. }
    \label{fig:charge_diff_mrchem}
\end{figure}

In Fig. \ref{fig:charge_diff_mrchem} we have plotted the charge difference $\Delta q(z)$ as a function of $z$ (see eq. \eqref{eq:charge_diff}) for (H$_2$O)$_2$ and (HF)$_2$ computed at Hartree--Fock level of theory using the multiwavelet approach. Multiwavelet Hartree--Fock calculations are presented for different numerical precisions, $10^{-5}$, $10^{-6}$ and $10^{-7}$, denoted MW5, MW6 and MW7, respectively. From  Fig. \ref{fig:charge_diff_mrchem}, we can see that calculations for all three precisions are right on top of each other, reflecting the fact that a numerical precision of 10$^{-5}$ already is at the complete basis set limit, for all practical purposes in this case. 

\begin{figure}[H]
    \centering
\includegraphics[width = 0.3\textwidth]{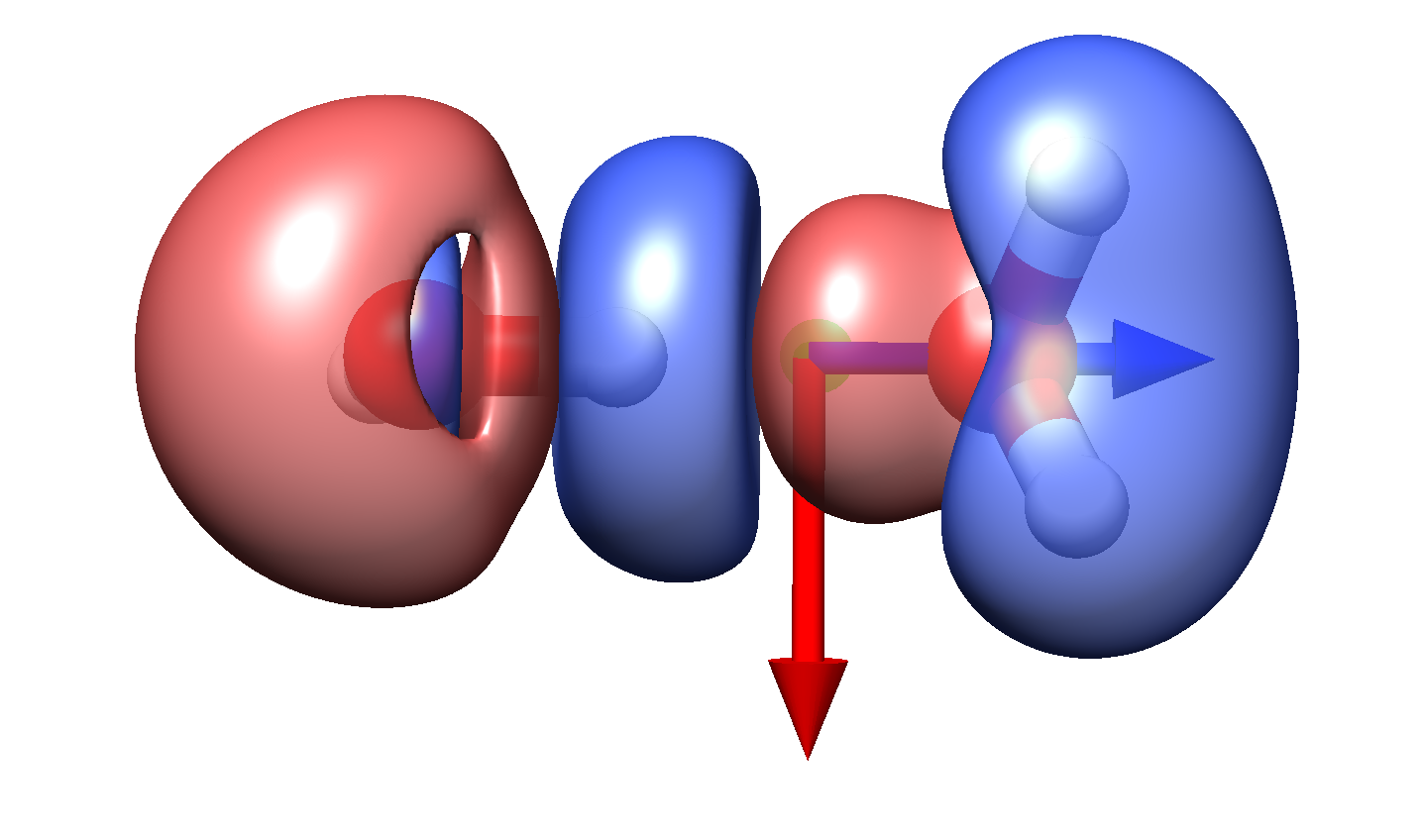}\includegraphics[width = 0.3\textwidth]{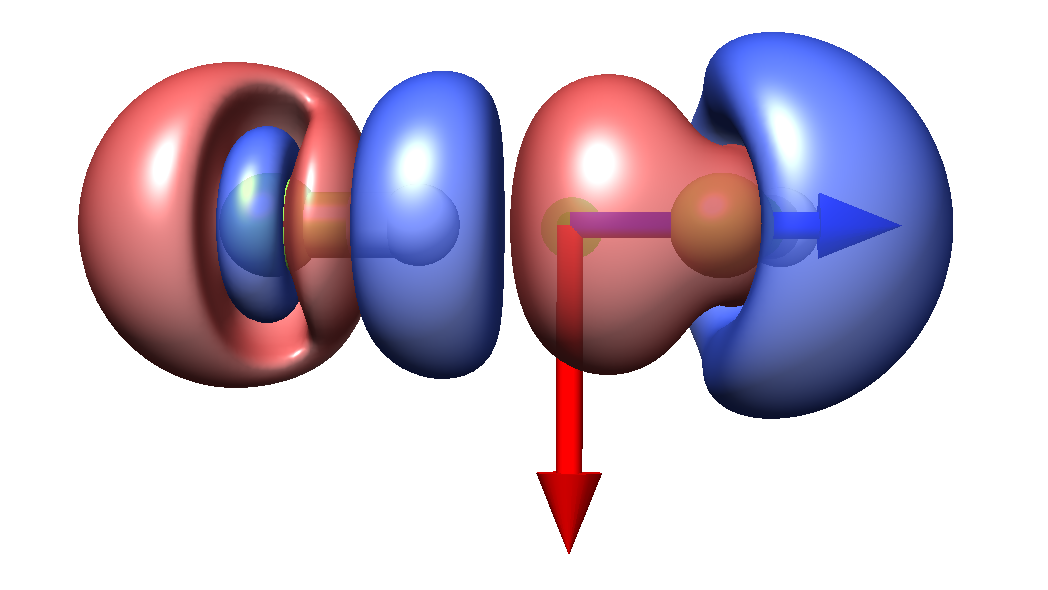}\\
\includegraphics[width = 0.3\textwidth]{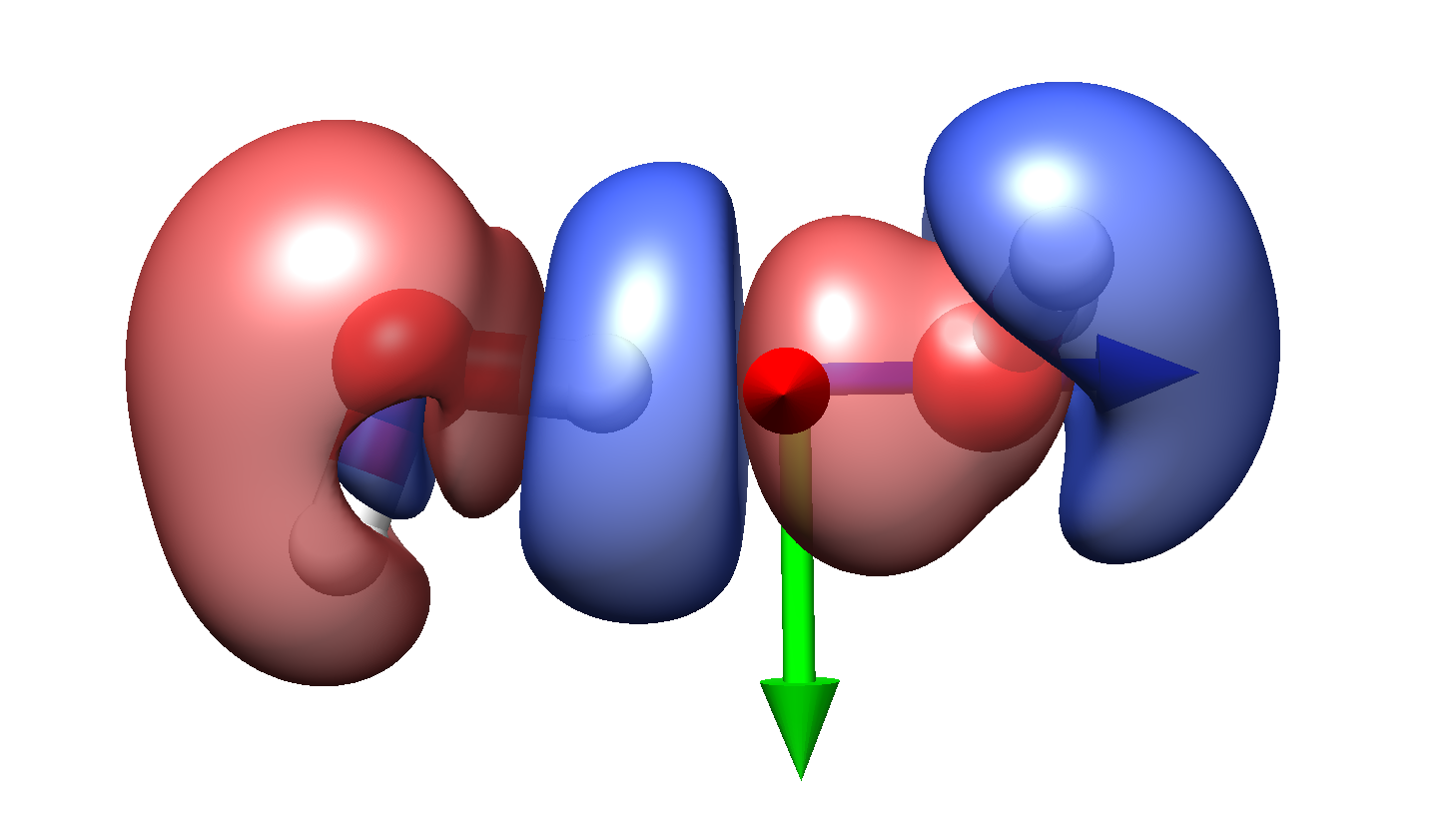}\includegraphics[width = 0.3\textwidth]{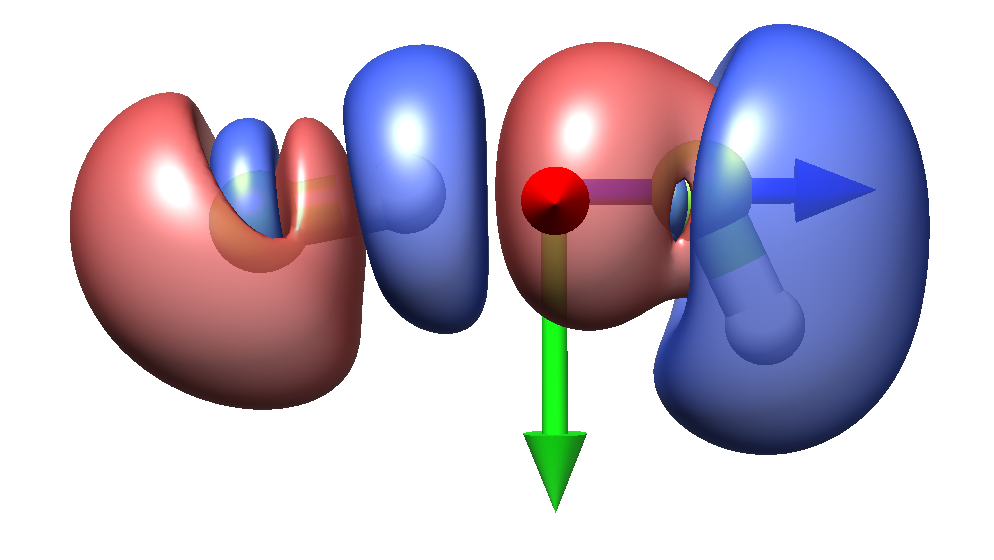}
    \caption{A visualization of the electronic density difference, $\Delta \rho$, on contour value 0.0003.  Regions with  negative charge relative to the isolated monomers is colored red and regions with positive charge relative to the isolated monomers is colored blue.  The coordinate system is indicated by red arrow (x-axis), green arrow (y-axis) and blue arrow (z-axis). Visualization is carried out using UCSF Chimera.\cite{pettersen2004ucsf-1ce}}
    \label{fig:water_diff_visual}
\end{figure}

The boundary between the two monomers is here defined as the local maximum of $\Delta q(z)$ in between the two monomers. The maximum lies at $z=-0.17$ Å for (H$_2$O)$_2$  and $z=-0.30$ Å for (HF)$_2$ (see Tables \ref{tab:water_extrema} and \ref{tab:hf_extrema}). The negative values of $z$ at these maxima are consistent with the expectation that the oxygen and fluoride require more space than the hydrogen in the bond. We note also that the maxima can be seen as the intermolecular nodal planes seen in Fig. \ref{fig:water_diff_visual}. The charge redistribution upon dimerization are the charge differences at these points. For \ce{(H2O)2} the amount of charge transfer from the electron donor (H-bond acceptor, see Fig. \ref{fig:molecule_definition}) is 14.7 millielectrons (me). For \ce{(HF)2} the amount of charge transfer from the electron donor (H-bond acceptor, see Fig. \ref{fig:molecule_definition}) is 12.3 me. For both dimers, the charge difference curve is negative at all points, meaning that, upon dimerization, the left monomer obtains excess electron density and thus negative charge. Hence, the charge difference function predicts that 14.7 me redistributes from the H-bond acceptor to the H-bond donor in \ce{(H2O)2}, and 12.3 me from H-bond acceptor to H-bond donor in \ce{(HF)2}.

\subsection{The effect of charge redistribution on dipole moments}

In Tables \ref{tab:water_dipole} and \ref{tab:hf_dipole} we have listed dipole components and magnitude for the  molecules in \ce{(H2O)2} and \ce{(HF)2}, respectively, for the Hartree--Fock/MW5 calculations presented in Fig. \ref{fig:charge_diff_mrchem}. To compute dipole moments of the individual molecules in the dimer, we have used the local maximum of $\Delta q(z)$, discussed above, as the division between the molecules. The dipole moment of the isolated molecules are listed for comparison. In section~\ref{sec:mrchem_results}, we determined that there is charge transfer in the dimer. We are, therefore, dealing with slightly charged systems, which makes the dipole moment origin-dependent. We have therefore chosen the center of charge for each molecule as the origin, thus eliminating the monopole contribution. We note that the dipole moments of the two isolated water molecules are slightly different, since the H-bond donor molecule and H-bond acceptor molecule have slightly different geometries from each other in the dimer. The same is the case for (HF)$_2$. Tables \ref{tab:water_dipole} and \ref{tab:hf_dipole} therefore reflect the impact of the dimerization itself, not intramolecular geometrically induced changes. To support the discussion, we have visualized  $\Delta\rho$ (see eq. \eqref{eq:rho_diff}) for (H$_2$O)$_2$ and (HF)$_2$ in Fig. \ref{fig:water_diff_visual}, where regions with excess electron density (relative to isolated monomers) are red and regions with electron density deficit are blue.

\begin{table}[H]
    \centering
    \begin{tabular}{lcccl}
        \hline
        Molecule& $\mu_x$ [a.u.] & $\mu_y$ [a.u.] &$\mu_z$ [a.u.] &$|\mu|$ [a.u.] \\
        \hline
      H-bond acceptor (isolated) &-0.0831&-0.6313&0.4633&0.7875\\
       H-bond acceptor (dimer)&-0.0871&-0.6615&0.3551&0.7558 (-4\%)\\
       H-bond donor (isolated) &0.0850&0.6675&0.4115&0.7888\\
        H-bond donor (dimer) &0.0878&0.6880&0.3913&0.7964 (+1\%)\\
        \hline
    \end{tabular}
    \caption{The dipole moment of the water molecules in the dimer and isolated.  See Fig. \ref{fig:molecule_definition} for H-bond acceptor and donor notation. The dipole moments are extracted from the MW5 Hartree--Fock calculations, and for the dimer the extremum at $z=-0.17$ Å is used as a division between molecules in the dimer (as discussed in text). The origin is set at the center of charge for all systems. All tabulated values are in a.u.} 
    \label{tab:water_dipole}
\end{table}

We first consider \ce{(H2O)2}. The charge redistribution results in small changes of the dipole moment. This can be seen from the change in magnitude, $|\mu|$ for the molecule in dimer relative to the isolated molecule. The dipole moment of the H-bond acceptor is reduced by 4\%, relative to the isolated monomer, whereas the dipole moment of the H-bond donor increases by 1\%. The changes for the H-bond acceptor stem mainly from changes to the $y$ and $z$ components. This can be seen from Fig. \ref{fig:water_diff_visual} (left) where two different views of  $\Delta\rho$ is given. Both illustrations show the asymmetry of $\Delta\rho$ on the z-axis (blue arrow) and the bottom illustration show the asymmetry of $\Delta\rho$  on the y-axis (green arrow).
However, as noted before, the overall change in dipole moment relative to the isolated monomers are small.

For (HF)$_2$ (see Table \ref{tab:hf_dipole}) we see slightly larger changes in the dipole moments than for (H$_2$O)$_2$. The dipole moment of the H-bond acceptor increases by 5\% relative to the isolated monomer, whereas the dipole moment of the H-bond donor increases by 8\% relative to the isolated monomer. Another point here is that the dipole moment of both H-bond acceptor and donor increases, whereas for (H$_2$O)$_2$ the dipole moment decreases for the H-bond acceptor (electron donor). 

\begin{table}[H]
    \centering
    \begin{tabular}{lcccl}
        \hline
        Molecule& $\mu_x$ [a.u.] & $\mu_y$ [a.u.] &$\mu_z$ [a.u.] &$|\mu|$ [a.u.] \\
        \hline
        H-bond acceptor (isolated) &-0.0001&0.6954&0.3238&0.7671\\
        H-bond acceptor (dimer)&-0.0001&0.7203&0.3620&0.8062 (+5\%)\\
        H-bond donor (isolated) &-0.0001&-0.1430&0.7702&0.7834\\
        H-bond donor (dimer) &-0.0001&-0.1592&0.8307&0.8458 (+8\%)\\
        \hline
    \end{tabular}
    \caption{The dipole moment of the HF molecules in the dimer and isolated. See Fig. \ref{fig:molecule_definition} for H-bond acceptor and donor notation. The dipole moments are extracted from the MW5 Hartree--Fock calculations, and for the dimer the extremum at $z=-0.30$ Å is used as a division between molecules in the dimer (as discussed in text). The origin is set at the center of charge for all systems. All tabulated values are in a.u.} 
    \label{tab:hf_dipole}
\end{table}

\subsection{Evaluating effects of BSSE on charge redistribution}

\begin{figure}[H]
    \centering
   \includegraphics[width = 1.0\textwidth]{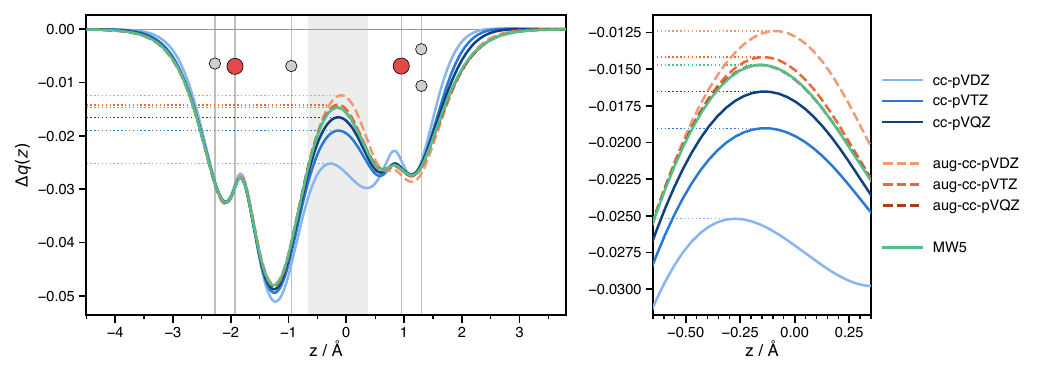} \includegraphics[width = 1.0\textwidth]{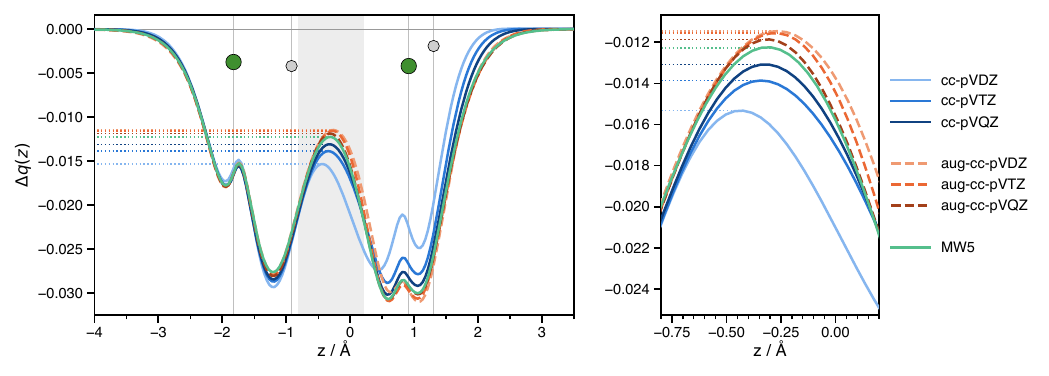}
    \caption{Charge difference, $\Delta q(z)$, upon dimerization for (H$_2$O)$_2$ and (HF)$_2$ computed at Hartree--Fock level using Dunning's non-augmented (cc-pVXZ) and augmented (aug-cc-pVXZ) correlation consistent AO basis sets with cardinal numbers X=D,T, and Q. MRChem results in the multiwavelet basis (discussed in Sec. \ref{sec:mrchem_results}) are presented for comparison.}
    \label{fig:charge_diff_all}
\end{figure}

In this section, we use the MW Hartree--Fock calculations to evaluate the effect of BSSE for atom-centered Gaussian basis functions on charge redistribution upon dimerization. In Fig. \ref{fig:charge_diff_all}, we have plotted $\Delta q(z)$ results for MW5 together with results using cc-pVXZ and aug-cc-pVXZ for X=D,T, and Q. 

We first consider the results for the series of non-augmented bases, cc-pVXZ. The $\Delta q(z)$ curve for cc-pVDZ looks qualitatively different in the H-bonding region, in particular for the water dimer. The extremum reflecting the division between the two molecules is displaced by -0.10 Å for (H$_2$O)$_2$ and -0.12 Å for (HF)$_2$, relative to the MW5 results (see Tables \ref{tab:water_extrema} and \ref{tab:hf_extrema}). At these extrema, the amounts of charge-transfer are 10.5 me (71 \%) larger for (H$_2$O)$_2$ and  3.0 me (24 \%) 
larger for (HF)$_2$ than for the MW5 calculation.  If we look at the results for cc-pVTZ and cc-pVQZ, in Fig. \ref{fig:charge_diff_all} and Tables  \ref{tab:water_extrema} and \ref{tab:hf_extrema}), we see that increasing the cardinal number decreases the error in amount of charge redistribution, both for (H$_2$O)$_2$ and (HF)$_2$. At cc-pVQZ level, the amount of charge redistribution relative to MW5 is overestimated by 1.8 me (12 \%) and 0.8 me (6 \%) for (H$_2$O)$_2$ and (HF)$_2$, respectively. Hence, all cc-pVXZ basis sets overestimate the charge-transfer upon dimerization. The overestimation of charge redistribution by the cc-pVXZ bases is not surprising, since it has been seen that small basis sets overestimate charge-transfer effects.\cite{sokalski1983improved-03c,stone2009charge-transfer-466,khaliullin2008analysis-a8d}

However, when we look at the results from the aug-cc-pVXZ series of calculations, we see that although the absolute deviation from the MW5 results are smaller (see Tables \ref{tab:water_extrema} and \ref{tab:hf_extrema}), they cause an underestimation of charge redistribution. For  (H$_2$O)$_2$, aug-cc-pVDZ underestimates charge-transfer by 2.3 me (-16 \% relative to MW5) while aug-cc-pVTZ underestimates by 0.5 me (-3 \%). With aug-cc-pVQZ we obtain almost the same result as for MW5. Hence, the examined augmented basis sets approach the complete basis set limit from an underestimation of the charge-transfer, whereas the opposite is the case for the non-augmented basis sets examined. The same can be seen for the (HF)$_2$ dimer. This is in contrast to discussions in literature mentioned in the introduction, where BSSE is  assumed to overestimate the charge-transfer.  However,  the results presented for (H$_2$O)$_2$ and (HF)$_2$ cannot be generalized to apply for all molecules. Furthermore, the charge-transfer computed in this paper is the result of all charge redistribution upon dimerization.  It therefore also likely includes effects from repulsion (Pauli and/or Coulomb) and polarization effects, as discussed in Ref. \citenum{shen2026is-476}. Nevertheless, the presented results indicate that the effect of BSSE on charge-transfer could be the opposite of what is presently assumed in literature, depending on the type of basis set used.

\begin{table}[H]
    \centering
    \begin{tabular}{ccc}
        \hline
        basis & charge-transfer [me]  & position [Å] \\
        \hline
        \hline
        MW5 & 14.7 & -0.17 \\
        \hline
        cc-pVDZ & 25.2 (+71 \%) & -0.27 \\
        cc-pVTZ & 19.0 (+29 \%) & -0.15 \\
        cc-pVQZ & 16.5 (+12 \%) & -0.15 \\
        \hline
        aug-cc-pVDZ & 12.4 (-16 \%) & -0.07 \\
        aug-cc-pVTZ & 14.2 (-3 \%) & -0.15 \\
        aug-cc-pVQZ & 14.7 (0 \%) & -0.15 \\ 
        \hline 
    \end{tabular}
    \caption{The $z$ coordinate at the extrema in the charge difference plots (Fig. \ref{fig:charge_diff_all}) and the amount of associated charge transfer for (H$_2$O)$_2$ at the Hartree--Fock level of theory given in milli electrons (me). The percentage deviation from the MW5 results are given in parenthesis.} 
    \label{tab:water_extrema}
\end{table}

\begin{table}[H]
    \centering
    \begin{tabular}{ccc}
        \hline
        basis & charge-transfer [me]  &  position [Å] \\
        \hline
        \hline
        MW5 & 12.3 & -0.30 \\
        \hline
        cc-pVDZ & 15.3 (+24 \%) & -0.42 \\
        cc-pVTZ & 13.9 (+13 \%) & -0.34 \\
        cc-pVQZ & 13.1 (+7 \%) & -0.30 \\
        \hline
        aug-cc-pVDZ & 11.5 (-7 \%) & -0.26 \\
        aug-cc-pVTZ & 11.6 (-6 \%) & -0.26 \\
        aug-cc-pVQZ & 11.9 (-3 \%) & -0.30 \\
        \hline 
    \end{tabular}
    \caption{The $z$ coordinate at the extrema in the charge difference plots (Fig. \ref{fig:charge_diff_all}) and the amount of associated charge transfer for (HF)$_2$ at the Hartree--Fock level of theory given in milli electrons (me). The percentage deviation from the MW5 results are given in parenthesis.}
    \label{tab:hf_extrema}
\end{table}

\section{Summary and concluding results}

Multiwavelet implementations of electronic-structure models provide a systematically improvable numerical representation of electronic densities, and they guarantee convergence to the complete basis set limit.  In this paper we exploited the multiwavelet framework at the Hartree--Fock level, to  explore basis set superposition free analysis of charge redistribution upon dimerization in two hydrogen bonded molecules,  (H$_2$O)$_2$ and (HF)$_2$. The analysis of the charge redistribution is carried out by using the charge difference function which integrates up (in real space) the dimer density relative to the isolated monomer densities. The nodal plane of the difference density in the intermolecular region is identified through the extremum of the charge difference function in the intermolecular region. This makes it possible to compute the amount of electron density transferred from one molecule to the other upon dimerization.

The multiwavelet results show that charge redistribution upon dimerization results in a charge-transfer for 14.7 me for (H$_2$O)$_2$ and 12.3 me for (HF)$_2$. Hence, we conclude that the charge-transfer persists at the basis set limit, as also seen by results using large Gaussian basis sets.\cite{khaliullin2008analysis-a8d,misquitta2013charge-ce3} Our work considers the total charge redistribution of upon dimerization. Therefore, it likely also includes effects from polarization and repulsion, as discussed in Ref. \citenum{shen2026is-476}, and that what they refer to as true charge-transfer is smaller.

The multiwavelet implementation further enables a study of how the basis set superposition error, arising from using incomplete atomic orbital basis sets, affects the amount of electronic charge redistributed from one molecule to the other upon dimerization. Using charge difference functions, we show that, contrary to common belief, augmented basis sets (aug-cc-pVXZ) underestimate rather then overestimate the amount of charge transfer. Hence, increasing the cardinal number from X=D to X=Q for an augmented basis set approaches the complete basis set from below. For non-augmented basis sets (cc-pVXZ) the amount of charge-transfer is overestimated. For both dimers investigated, aug-cc-pVQZ gave charge redistribution results close to that of the multiwavelet implementation. 

\section*{Acknowledgement}

N.G. and L.F. acknowledge the financial support from the Research Council of Norway through its Centres of Excellence scheme (Hylleraas centre, 262695) and the FRIPRO scheme (ReMRChem, 324590). I.-M.H. acknowledges funding from the European Research Council (ERC, OpenQuantum, 101170817).
The support from NOTUR -- the Norwegian Metacenter for Computational Science through grant nn14654k of compute time is greatly appreciated.

For author credit, we use the CRediT taxonomy\cite{Allen:2014kj, Brand:2015jr}. The “Investigation” role also includes the “Methodology”, “Software”, and “Validation” roles. The “Analysis” role also includes the “Formal analysis” and “Visualization” roles. The “Funding acquisition” role also includes the “Resources” role. We visualize contributor roles in the following authorship attribution matrix,

\newcommand{\major}{\cellcolor{blue!100}}
\newcommand{\minor}{\cellcolor{blue!25}}
\begin{table}[H]
  \caption{Levels of contribution: \textcolor{blue!100}{major}, \textcolor{blue!25}{support}.}
  \label{tbl:example}
  \begin{tabular}{lccc}
    \toprule
                              & N.G.   & L.F.   & I.-M.H.\\
    \midrule                                     
    Conceptualization         &        & \minor & \major \\ 
    Investigation             & \major & \minor & \major \\ 
    Data curation             & \major &        & \minor \\ 
    Analysis                  & \major & \major & \major \\ 
    Supervision               &        & \major & \major \\ 
    Writing -- original draft & \major & \minor & \major \\
    Writing -- revisions      & \major & \major & \major \\
    Funding acquisition       &        & \major & \major \\ 
    Project administration    &        & \major & \major \\
    \bottomrule
  \end{tabular}
\end{table}

\bibliography{references}

\end{document}